\documentclass[aps,prd,twocolumn,superscriptaddress,nofootinbib,floatfix]{revtex4-2}
\usepackage{amsmath,amssymb}
\usepackage{graphicx}
\usepackage{pgfplots}
\usepackage{orcidlink}
\pgfplotsset{compat=1.17}
\usetikzlibrary{arrows.meta,decorations.pathreplacing}
\hypersetup{colorlinks=true,allcolors=blue}
\newcommand{\F}{\mathcal{F}}
\newcommand{\FF}{\mathbb{F}}
\newcommand{\Phph}{\Phi_{\rm ph}}
\newcommand{\Phth}{\Phi_{\rm th}}

\begin{document}

\title{Can a regular charged black hole lose its horizon?}

\author{Ankit Anand\orcidlink{0000-0002-8832-3212}}
\email{ankitanandp94@gmail.com}
\affiliation{Indian Institute of Technology Bhubaneswar, Argul, Jatni, Khordha 752050, Odisha, India}

\author{Kimet Jusufi\orcidlink{0000-0003-0527-4177}}
\email{kimet.jusufi@unite.edu.mk}
\affiliation{Physics Department, State University of Tetovo, Ilinden Street nn, 1200 Tetovo, North Macedonia}

\begin{abstract}
We revisit Wald's thought experiment for regular charged black holes. At first order in the test charge, two potentials decide the outcome: the physical potential felt by a charge at the horizon, and the slope of the extremal mass curve, which plays the role of the potential in the first law. If they are equal, as in Reissner--Nordstr\"om, the horizon is marginally protected. If they differ, exactly one sign of charge can leave the final stationary geometry without a horizon. For black holes built from a smeared mass and a smeared charge, including the one inspired by T-duality, we prove that this sign is opposite to that of the hole. The Ay\'on-Beato--Garc\'ia solution instead favors like charges. Absorbing an opposite charge can take an extremal T-duality black hole to a charged, regular geometry without a horizon but with two light rings, whose stability remains open. The infalling partner of a Schwinger pair carries this opposite charge. We show that local instability of the throat and escape of the outgoing partner to infinity are separate conditions: sufficiently heavy species can be unstable without being able to escape. For a Planck-scale zero-point length, an elementary charge never triggers the instability if the bare mass is positive. Escape does not guarantee that the horizon survives: on part of the physical branch, a species with charge-to-mass ratio between 1 and 1.12 can escape only with an energy that removes the horizon at first order.
\end{abstract}

\maketitle

\section{Introduction}\label{sec:intro}
Gravitational collapse can end in a singularity~\cite{Penrose:1964wq}, and weak cosmic censorship proposes that a horizon always hides it~\cite{Penrose1969}. Can a charged black hole lose its horizon without exposing a singularity? In the Kerr--Newman family it cannot: without a horizon, the singularity is naked. Wald's thought experiment~\cite{Wald1974} tests whether a particle capable of driving an extremal black hole beyond its horizon bound can actually enter. In extremal Reissner--Nordstr\"om (RN), electrostatic repulsion excludes the required particles. Near extremality an apparent window opens~\cite{Hubeny1999}, but second-order effects close it under the assumptions of the Einstein--Maxwell analysis~\cite{IsoyamaSagoTanaka2011,SorceWald2017}.

Regular metrics~\cite{Bardeen1968, AyonBeatoGarcia1998, Bronnikov2001, Hayward2006} separate the existence of a horizon from the regularity of the center. Losing the horizon would then expose only a regular core. Li and Bambi~\cite{LiBambi2013} concluded that regular black holes can be destroyed, whereas a second-order analysis of a static, electrically charged example found that the horizon survives~\cite{JiangGao2020}. The outcome thus depends on both the stationary family and the matter dynamics. Most regular metrics are not derived from a complete action, so it is not obvious that their first law agrees with the way test particles move in them. Wald's experiment exposes such a mismatch. Ghosh, Mishra and Sarkar~\cite{GMS2021} derived a first-order overcharging criterion for static black holes, later extended to rotating geometries~\cite{BSS2025}. For the Ay\'on-Beato--Garc\'ia (ABG) solution, test particles and fields can remove the horizon at and near extremality~\cite{MiaoYang2025}. These studies ask mainly whether a black hole can be overcharged. We extend the energy comparison to both signs of charge. A bound particle of opposite charge can reduce the mass of the black hole as well as its charge. The key question is whether the mass can fall faster than the extremal bound. We address it for the zero-point-length geometry inspired by T-duality~\cite{Padmanabhan1997,NicoliniSpallucciWondrak2019,GaeteJusufiNicolini2022}, extending preliminary work~\cite{DAEproc}. In the neutral case, the zero-point length has been linked to a topological protection of regularity~\cite{Anand:2026pyv}.

Pair production offers a natural source of such particles, because the infalling partner of a Schwinger pair carries precisely this sign. Chen, Jusufi and Singleton~\cite{ChenJS} found that the local scalar instability of the T-duality throat disappears near the neutral endpoint of the extremal branch. Their criterion is local and does not determine what reaches infinity. A pair created in the throat discharges the black hole only if one partner escapes, and the energy it carries away decides whether the remaining geometry keeps its horizon. We therefore compare this criterion with the classical energy interval.

Our main results are as follows. For a class of extended sources that includes the T-duality black hole, only opposite charges can satisfy both the entry and the removal bounds at first order. The ABG solution favors like charges, so regularity alone does not fix the sign. Both reflect a mismatch between the first law and the electrostatics of test charges. A partial discharge of the T-duality black hole can lead to a regular, horizonless geometry with two light rings. Local instability and escape to infinity are distinct: unstable light species can also escape, but some heavy ones cannot.

These statements are kinematic: they compare stationary solutions with a fixed source profile and omit the self-force and the source response.

Sections~\ref{sec:general} and~\ref{sec:thermo} derive the bounds and relate them to the first law. Sections~\ref{sec:tduality}--\ref{sec:examples} apply them to the T-duality black hole and other models, Secs.~\ref{sec:pair} and~\ref{sec:backreaction} treat Schwinger emission and backreaction, and Sec.~\ref{sec:conclusions} concludes. We use $G=c=4\pi\varepsilon_0=1$.

\section{Wald's experiment and horizon stability}\label{sec:general}

We consider a static, spherically symmetric charged black hole
\begin{equation}
ds^2=-f(r)\,dt^2+\frac{dr^2}{f(r)}+r^2d\Omega^2,\qquad A=-\varphi(r)\,dt,
\label{eq:metric}
\end{equation}
with $\varphi(\infty)=0$, $Q>0$ and $\partial_M f<0$. We assume that the global threshold for horizons is a smooth curve $M_{\rm ext}(Q)$, on which $f$ has a double root at $r=u$. Independent length scales are held fixed.

A test particle of mass $m$ and charge $q$ has a conserved energy associated with the time-translation symmetry,
\begin{equation}
E=mf\,\dot t+q\varphi,
\label{eq:energy}
\end{equation}
where the dot denotes proper-time differentiation. For a massive particle crossing the future horizon, the kinetic contribution $mf\,\dot t=-m\,\dot x_\mu\xi^\mu$ is strictly positive, because $\xi=\partial_t$ is there the future-directed horizon generator. Hence
\begin{equation}
E>q\,\varphi(r_+)\equiv q\,\Phph ,
\label{eq:enter}
\end{equation}
where equality is a limiting value. To test whether a radial trajectory reaches the horizon from a specified release point, one must also examine
\begin{equation}
 m^2\dot r^2=(E-q\varphi)^2-m^2 f .
\label{eq:radial}
\end{equation}
On the future-directed branch, $E\ge V_+(r)=q\varphi(r)+m\sqrt{f(r)}$ throughout the trajectory. We use this condition in Secs.~\ref{sec:tduality} and~\ref{sec:object}.

After absorption the black hole has mass $M+E$ and charge $Q+q$. Our main assumption is that the final geometry belongs to the same stationary family, with an unchanged source profile. For an extended source this is a strong condition. If a fraction $g_Q(u)$ of the charge is enclosed at the old horizon radius, then a part $[1-g_Q(u)]\,q$ of the absorbed charge must end up outside it. For the T-duality black hole of Sec.~\ref{sec:tduality} with $u=2l_0$ this part is about $28\%$. The rearrangement is linear in $q$, the same order as the energy window derived below. The window therefore describes which stationary states are kinematically available, not how the source reaches them.

Starting from an extremal black hole, the final state has no horizon if its mass is smaller than the extremal mass for the new charge, $M+E<M_{\rm ext}(Q+q)$. To first order in $q$ this requires the slope of the extremal curve, which we obtain by differentiating the condition $f(u(Q);M_{\rm ext}(Q),Q)=0$ along the extremal family. The term proportional to $du/dQ$ drops out because $f'(u)=0$, and we find
\begin{equation}
\frac{dM_{\rm ext}}{dQ}=-\frac{\partial_Qf}{\partial_Mf}\bigg|_{r=u}\equiv\Phth .
\label{eq:Phth}
\end{equation}
At first order the candidate final mass lies below the extremal bound when
\begin{equation}
E<q\,\Phth .
\label{eq:remove}
\end{equation}
The bounds~\eqref{eq:enter} and~\eqref{eq:remove} are compatible precisely when
\begin{equation}
q(\Phth-\Phph)>0 .\label{eq:sign}
\end{equation}

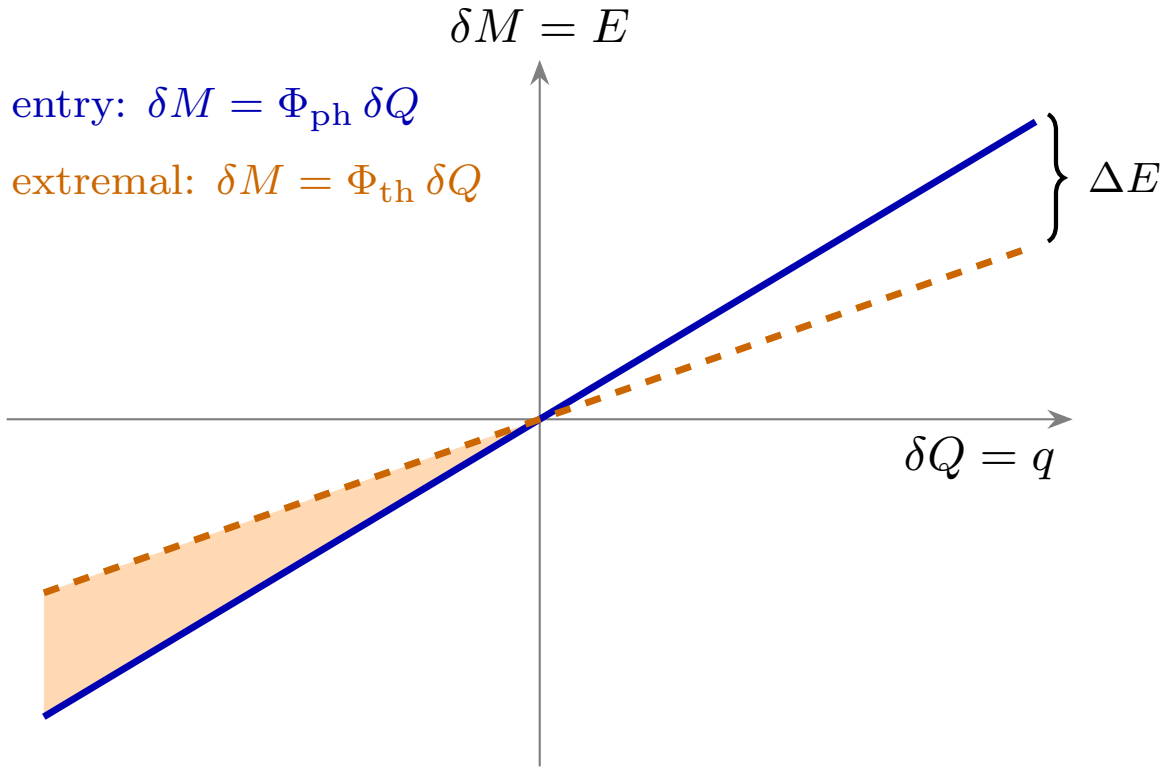
\begin{figure}[t]
\centering
\begin{tikzpicture}[scale=0.82]
  \fill[orange!30] (0,0) -- (-4,-2.4) -- (-4,-1.4) -- cycle;
  \draw[-{Stealth},gray] (-4.3,0) -- (4.3,0) node[below left,black] {$\delta Q=q$};
  \draw[-{Stealth},gray] (0,-2.8) -- (0,2.9) node[above,black] {$\delta M=E$};
  \draw[blue!70!black,line width=1.3pt] (-4,-2.4) -- (4,2.4);
  \draw[orange!80!black,line width=1.3pt,dashed] (-4,-1.4) -- (4,1.4);
  \draw[decorate,decoration={brace,amplitude=3pt,mirror},thick] (4.1,1.435) -- (4.1,2.46)
        node[midway,right=4pt] {\footnotesize $\Delta E$};
  \node[blue!70!black,anchor=west,font=\footnotesize] at (-4.4,2.5) {entry: $\delta M=\Phph\,\delta Q$};
  \node[orange!80!black,anchor=west,font=\footnotesize] at (-4.4,1.9) {extremal: $\delta M=\Phth\,\delta Q$};
\end{tikzpicture}
\caption{Energy bounds for $\FF<1$. Above the solid line the horizon-crossing condition holds. Below the dashed line the stationary final mass falls below extremality. The shaded intersection selects $q<0$. The interval on the right measures the margin that protects the horizon when $q>0$.}
\label{fig:plane}
\end{figure}

For $\Phph>0$ the comparison is conveniently expressed through
\begin{equation}
\FF(u)\equiv\frac{\Phth(u)}{\Phph(u)} .
\label{eq:FF}
\end{equation}
For RN, $\Phth=\Phph=Q/u=1$ and hence $\FF=1$. For $\FF>1$ the incident charge must be positive. For $\FF<1$ it must be negative, and the allowed interval becomes
\begin{equation}
-|q|\,\Phph<E<-|q|\,\Phth .
\end{equation}
When $\Phth>0$ this requires a negative energy, as in an electric Penrose process, so the particle cannot arrive from infinity and must be released at finite radius. At first order an extremal hole therefore has exactly one open channel unless $\FF=1$, in which case both are closed, but only marginally. Figure~\ref{fig:plane} illustrates the interval, whose width for the allowed sign is
\begin{equation}
\Delta E=|q|\,\Phph\,\big|1-\FF\big| .
\label{eq:width}
\end{equation}

\section{First law and horizon area}\label{sec:thermo}

The slope $\Phth$ also has a thermodynamic meaning. Away from extremality, varying $f(r_+;M,Q)=0$ gives
\begin{equation}
 \delta M=\frac{f'(r_+)}{|\partial_M f|}\,\delta r_+
       +\Phth(r_+)\,\delta Q ,\qquad \Phth(r)\equiv\frac{\partial_Q f}{|\partial_M f|} .
\label{eq:firstlaw}
\end{equation}
For a nonextremal horizon, absorption changes the area by an amount proportional to $E-q\Phth(r_+)$. At the entry threshold, the area decreases if $q[\varphi(r_+)-\Phth(r_+)]<0$. If the potential difference retains its sign up to extremality, the same sign of charge can remove the extremal horizon. The area comparison assumes that a final horizon exists.

For a local, diffeomorphism-invariant Lagrangian $L(g,A)$ with fixed couplings and no other matter outside the horizon, the Iyer--Wald construction~\cite{IyerWald1994} gives
\begin{equation}
 \delta M=T\,\delta S_{\rm W}+\Phph\,\delta Q ,
 \label{eq:waldlaw}
\end{equation}
where $T$ is the Hawking temperature and $S_{\rm W}$ is the Wald entropy. At extremality, $T=0$ implies $dM_{\rm ext}/dQ=\Phph$ and hence $\FF=1$.

A mismatch can arise from exterior matter or solution-dependent couplings~\cite{Rasheed1997}. This result does not cover nonlocal actions, such as the one behind the T-duality model~\cite{GaeteJusufiNicolini2022}. A mismatch can also arise from exterior matter or solution-dependent couplings~\cite{Rasheed1997}. In such cases the first law may contain additional terms~\cite{MaZhao2014,ZhangGao2018} whose contributions cannot be inferred from $\FF$ alone.

\section{The charged T-duality black hole}\label{sec:tduality}

The zero-point length $l_0$ regularizes the electrostatic potential according to \cite{GaeteJusufiNicolini2022}
\begin{equation}
\varphi(r)=\frac{Q}{\sqrt{r^2+l_0^2}} .
\label{eq:phiTD}
\end{equation}
We measure lengths, masses and charges in units of $l_0$ and write $x=r/l_0$. Let $h$ denote the fraction of bare mass or charge inside radius $x$, and $m_Q$ the enclosed field energy. Then
\begin{equation}
 h(x)=\frac{x^3}{(1+x^2)^{3/2}},\qquad
 m_Q(x)=\frac{Q^2}{2}I(x),
 \label{eq:profiles}
\end{equation}
where
\begin{equation}
I(x)=\int_0^x\frac{s^4\,ds}{(1+s^2)^3},\qquad I_\infty=\frac{3\pi}{16} .
\end{equation}
With $M$ the Arnowitt--Deser--Misner (ADM) mass, the metric function reads~\cite{GaeteJusufiNicolini2022}
\begin{equation}
f=1-\frac{2Mx^2}{(1+x^2)^{3/2}}+\frac{Q^2x^2\F(x)}{(1+x^2)^2},
\label{eq:fTD}
\end{equation}
with the charge form factor
\begin{equation}
\F(x)=\frac{(1+x^2)^2}{x^3}\Big[I_\infty h(x)-I(x)\Big].
\label{eq:Fint}
\end{equation}
Setting $s=\tan\theta$ in the integral gives~\cite{GaeteJusufiNicolini2022}
\begin{equation}
\F=\tfrac{3\pi}{16}\sqrt{1+x^2}-\frac{3}{8}\frac{(1+x^2)^2}{x^3}\arctan x+\frac{5}{8}+\frac{3}{8x^2}.
\label{eq:Fexplicit}
\end{equation}
Near the center, the metric depends on the bare mass $m_0$ through
\begin{equation}
 f(x)=1-2m_0x^2+O(x^4),\qquad m_0=M-\frac{3\pi Q^2}{32}.
 \label{eq:core}
\end{equation}
Regularity permits either sign of $m_0$, but nonnegative central density requires $m_0\ge0$.

The double-root conditions $f(u)=f^\prime(u)=0$ yield~\cite{ChenJS}
\begin{align}
Q_{\rm ext}^2&=\frac{(u^2-2)(1+u^2)^2}{u^3D},\label{eq:Qext}\\
M_{\rm ext}&=-\frac{(1+u^2)^{3/2}\big[2\F(1-u^2)+u(1+u^2)\F'\big]}{2u^3D}.\label{eq:Mext}
\end{align}
Here $\F$ and $\F^\prime$ are evaluated at $u$, with
\begin{equation}
 D(u)=u\F(u)-(1+u^2)\F^\prime(u).
 \label{eq:denominator}
\end{equation}
The physical branch extends from the neutral solution at $u=\sqrt2$ to the zero of $m_0$ at $u_{\rm b}\simeq2.61$.

Equation~\eqref{eq:Phth} applied to Eq.~\eqref{eq:fTD} gives
\begin{equation}
\Phth=\varphi(u)\,\F(u),\qquad \FF(u)=\F(u).
\label{eq:FFTD}
\end{equation}

To establish $\F(x)<1$, write $1-\F=(1+x^2)^2G(x)/x^3$, where
\begin{equation}
G(x)=\frac{x^3}{(1+x^2)^2}+I(x)-I_\infty h(x).
\end{equation}
The function $G$ satisfies $G(0)=G(\infty)=0$ and
\begin{equation}
G'(x)=\frac{3x^2}{(1+x^2)^{5/2}}\left[\frac{1}{\sqrt{1+x^2}}-\frac{3\pi}{16}\right].
\end{equation}
The derivative changes sign only once, from positive to negative. Hence $G(x)>0$ and $\F(x)<1$ for all $x>0$.

Only an oppositely charged particle can therefore satisfy both bounds. At $Q=0$ both potentials vanish, and $\F(\sqrt2)$ gives the limiting ratio as $Q\to0$.

A particle of charge $q=-|q|$ released from rest at $x_c>u$ has energy
\begin{equation}
 E=m\sqrt{f(x_c)}-|q|\varphi(x_c).
 \label{eq:releaseenergy}
\end{equation}
The upper bound~\eqref{eq:remove} therefore requires
\begin{equation}
m\sqrt{f(x_c)}<|q|\,[\varphi(x_c)-\Phth(u)].
\label{eq:release}
\end{equation}
As $x_c\to u^+$ the left-hand side vanishes while the right-hand side stays positive for $Q>0$, so suitable release points always exist. Close to the double root, $m\sqrt f-|q|\varphi$ increases outward, permitting inward motion. The point-particle description is an idealization here, because the model itself smears charge over $l_0$.

For a near-extremal hole, write $r_+=u+\Delta_+$. Expanding the horizon condition at fixed charge gives the excess mass
\begin{equation}
 \mu\equiv M-M_{\rm ext}(Q)
 \simeq\frac{f''(u)}{2|\partial_M f(u)|}\,\Delta_+^2 .
 \label{eq:massexcess}
\end{equation}
To first order in $q$, the energy bounds overlap if
\begin{equation}
 \mu<q\big[\Phth(u)-\varphi(r_+)\big].
 \label{eq:nearoverlap}
\end{equation}
The coefficient of $q$ changes sign at
\begin{equation}
 \Delta_c=\sqrt{(1+u^2)/\F(u)^2-1}-u .
\end{equation}
Equation~\eqref{eq:release} also bounds the release radius of a particle outside an extremal hole. Since $x_c-u<\Delta_c$ and $\Delta_c<1$ throughout the physical branch, the particle must originate within one zero-point length of the horizon in areal radius. For a nonextremal hole with $\Delta_+>\Delta_c$, only like charges can satisfy the linearized bounds. The minimum required charge diverges as $\Delta_+$ approaches $\Delta_c$, so the linear approximation becomes unreliable near the transition.

The first-order analysis leaves open whether a finite charge transfer closes the window. Within the stationary family this depends on the curvature of the extremal mass curve. Expanding the upper bound to second order, the signed width of the interval between crossing and removal, positive when the window is open, becomes
\begin{equation}
 \Delta E(q)=q(\Phth-\Phph)+\tfrac12q^2M_{\rm ext}''(Q)+O(q^3),
\label{eq:secondorder}
\end{equation}
with $M_{\rm ext}''=(d\Phth/du)/(dQ_{\rm ext}/du)$.
At the neutral endpoint, $M_{\rm ext}''=\F(\sqrt2)/\sqrt3$. Numerical evaluation shows that this curvature decreases along the physical branch but remains positive. The extremal mass curve therefore lies above its tangents. For opposite charges, the quadratic correction widens the interval allowed at first order.

The exact stationary bound derived in Sec.~\ref{sec:object} confirms this trend. For like charges the window remains closed in the test-particle regime. Near the neutral endpoint it can open when the incident charge becomes comparable to the charge of the hole, where the approximation breaks down. The self-force also contributes at quadratic order. Convexity thus constrains the stationary family alone and leaves the dynamical outcome open.

With $T=f^\prime(r_+)/4\pi$ and $S=\pi r_+^2$, varying the nonextremal horizon condition at fixed $l_0$ gives
\begin{equation}
 \delta M=T\,\delta\tilde S+\varphi(r_+)\,\F(r_+)\,\delta Q ,\qquad \delta\tilde S=\frac{\delta S}{h(r_+)} ,
\label{eq:firstlawTD}
\end{equation}
with the corrected entropy
\begin{equation}
 \tilde S=2\pi\bigg[\frac32\,r_+\sqrt{1+r_+^2}-\frac{(1+r_+^2)^{3/2}}{r_+}+\frac32\,{\rm arcsinh}\,r_+\bigg]
\label{eq:Stilde}
\end{equation}
up to a constant. Redefining the entropy absorbs the factor $1/h$ but cannot change the potential multiplying $\delta Q$, which remains $\varphi\F$ rather than $\varphi$. An opposite charge with $-|q|\varphi < E<-|q|\varphi\F$ therefore enters and reduces the horizon area, in either definition of the entropy.

\section{From black holes to horizonless compact objects}\label{sec:object}

For convenience, define
\begin{equation}
 a(x)=\frac{h(x)}{x},\qquad b(x)=\frac{x^2\F(x)}{(1+x^2)^2}.
 \label{eq:metriccoeff}
\end{equation}
At fixed charge $Q^\prime$, the minimum mass compatible with a horizon is
\begin{equation}
M_{\rm crit}(Q')=\min_{x>0}\frac{1+Q'^2\,b(x)}{2\,a(x)} .
\label{eq:Mcrit}
\end{equation}
For an extremal initial state with mass $M_0$ and charge $Q_0$, the exact stationary bound combined with the test-particle crossing condition reads
\begin{equation}
q\,\varphi(u)\ <\ E\ <\ M_{\rm crit}(Q_0+q)-M_0 .
\label{eq:exactwindow}
\end{equation}

What would replace the black hole if the energy window in Eq.~\eqref{eq:exactwindow} were populated? Consider partial discharge with $0<Q_f=Q_0+q<Q_0$ and $M_f=M_0+E$, and let $\delta=M_{\rm crit}(Q_f)-M_f>0$. Since the metric is linear in the mass, we have the exact identity
\begin{equation}
 f(x;M_f,Q_f)=f(x;M_{\rm crit}(Q_f),Q_f)+2a(x)\,\delta .
 \label{eq:lift}
\end{equation}
At the critical mass the first term is nonnegative by Eq.~\eqref{eq:Mcrit}, and $a(x)>0$ for $x>0$. Thus $f$ is strictly positive everywhere, including at the regular center where $f(0)=1$. In the example below the bare mass also stays positive. The object retains a nonzero asymptotic charge. Its electric field vanishes linearly at the center, and its potential remains finite. Unlike the superextremal RN solution, this configuration has no exposed curvature singularity.

A small mass deficit can leave a large gravitational redshift. Let $u_f$ be the radius of a nondegenerate minimum of the critical metric at charge $Q_f$. The minimum shifts by $O(\delta)$, so its value is
\begin{equation}
 f_{\min}=2a(u_f)\delta+O(\delta^2).
\end{equation}
For radiation reaching infinity from a static emitter at this minimum, the redshift $z$ satisfies $1+z=f_{\min}^{-1/2}$. A large redshift is therefore possible in the absence of a horizon.

\begin{figure}[t]
\centering
\includegraphics[width=0.97\columnwidth]{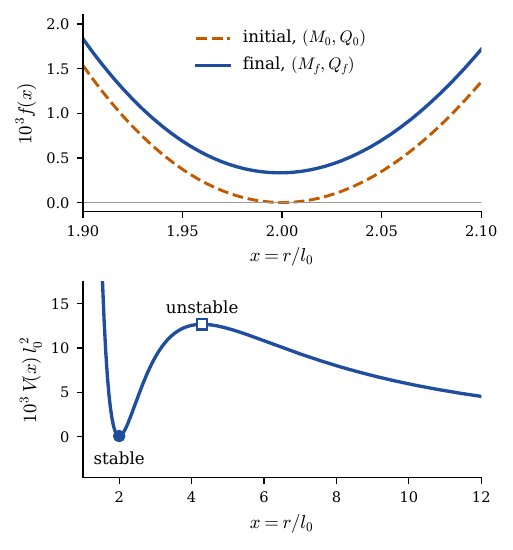}
\caption{Partial discharge in the stationary family for $u=2l_0$ and $q=-10^{-3}Q_0$. Top panel: the double zero of the initial metric function (dashed) is lifted above zero in the final one (solid). Bottom panel: the final null geodesic potential $V=f/x^2$ has a minimum and a maximum. The labels refer to the radial stability of the circular null geodesics.}
\label{fig:compact}
\end{figure}

Consider a particle released from rest just outside the extremal horizon in Fig.~\ref{fig:compact}. The effective potential $m\sqrt f+q\varphi$ increases outward throughout the release interval, so the particle can fall inward. Its conserved energy lies strictly between the two bounds in Eq.~\eqref{eq:exactwindow} (Table~\ref{tab:release}). After absorption the minimum of $f$ is positive but small. The horizon disappears in the stationary description, while the redshift remains large.

\begin{table}[t]
\caption{Partial discharge for $u=2$, $x_c=2.1$, $q=-10^{-3}Q_0$ and $m=|q|$, in units with $l_0=1$. The three energies share the same scale.}
\label{tab:release}
\begin{ruledtabular}
\begin{tabular}{lr}
Quantity & Value\\
\hline
Initial charge $Q_0$ & $2.349760$\\
Initial mass $M_0$ & $2.309261$\\
Crossing threshold $10^3 E_{\rm min}$ & $-2.46923$\\
Particle energy $10^3 E$ & $-2.28744$\\
Removal threshold $10^3 E_{\rm max}$ & $-1.82291$\\
Mass deficit $\delta$ & $4.64524\times10^{-4}$\\
Metric minimum $f_{\min}$ & $3.32471\times10^{-4}$\\
Redshift $z$ & $53.8$
\end{tabular}
\end{ruledtabular}
\end{table}

Circular null geodesics occur at extrema of the effective potential,
\begin{equation}
 V(x)=\frac{f(x)}{x^2},\qquad xf^\prime(x)-2f(x)=0.
 \label{eq:lightrings}
\end{equation}
As Fig.~\ref{fig:compact} shows, the inner light ring lies at a minimum of $V$ and is radially stable. The outer light ring lies at a maximum and is unstable. The final geometry thus remains ultracompact after the horizon disappears.

Carballo-Rubio \emph{et al.}~\cite{CarballoRubio2023} have already connected regular black holes to horizonless stars with inner and outer light rings, using the Hayward family, and constructed dynamical geometries between the two. Here the connection arises from absorbing opposite charge at fixed $l_0$. The stable light ring raises a question of stability. Simulations of ultracompact bosonic stars~\cite{Cunha2023} found that it triggers an instability, which leads to a less compact star or to collapse into a black hole. Later simulations of other ultracompact boson stars with light rings~\cite{Marks2025} found long-term stable evolutions, so the outcome appears to depend on the model. It has not been tested for the present source.

A stellar interpretation also requires a matter model. The density extends to infinity, with no prescribed stellar surface. In an effective Einstein description, $G^t{}_t=G^r{}_r$ enforces $p_r=-\rho$ for the total source, and the response of the anisotropic stresses and charge distribution is unspecified. The example therefore establishes neither the dynamical formation nor the stability of a charged star.

\section{Comparison with other regular black holes}\label{sec:examples}

To see how general these conclusions are, we apply the same analysis to other geometries. For metrics of the form $f=1-2Ma(r)+Q^2b(r)$, with $a$ and $b$ independent of $M$ and $Q$, the ratio of potentials is
\begin{equation}
\FF(u)=\frac{Q\,b(u)}{a(u)\,\varphi(u)} .
\end{equation}

Let $g_M$ and $g_Q$ be the enclosed fractions of bare mass and charge. We take them to be independent of $M$ and $Q$, strictly between zero and one at finite positive radius, and approaching unity at infinity. We assume a finite field energy, set by $I(r)=\int_0^r g_Q^2(s)\,ds/s^2$, and the potential $\varphi(r)=Q\int_r^\infty g_Q(s)\,ds/s^2$. Normalizing the mass at infinity gives
\begin{equation}
a=\frac{g_M}{r},\qquad b=\frac{I_\infty\,g_M-I}{r}.
\end{equation}
Subtracting the physical potential from $\Phth=Qb/a$ yields
\begin{align}
\Phth-\Phph=-Q\bigg[&\int_u^\infty\frac{g_Q(1-g_Q)}{r^2}\,dr\notag\\
&+I(u)\,\frac{1-g_M(u)}{g_M(u)}\bigg].
\label{eq:smeared}
\end{align}
Both terms inside the brackets are positive, and hence $\FF<1$. The first compares the linear dependence of the potential on $g_Q$ with the quadratic field energy. The second follows from subtracting this energy from the ADM mass before smearing the bare mass. The T-duality black hole, with $g_M=g_Q=h$, belongs to this class, so Eq.~\eqref{eq:smeared} confirms the direct proof of Sec.~\ref{sec:tduality} and shows that the result does not rely on the specific form of $h$. If both profiles instead reach unity inside the horizon, the RN exterior restores equality.

The sign in Eq.~\eqref{eq:smeared} does not depend on the bare mass. Physically, however, a positive bare mass requires $M>Q^2I_\infty/2$. Large extremal holes with $M\simeq Q$ violate this condition once $Q\gtrsim2/I_\infty$, so the physical branch of such a family is bounded.

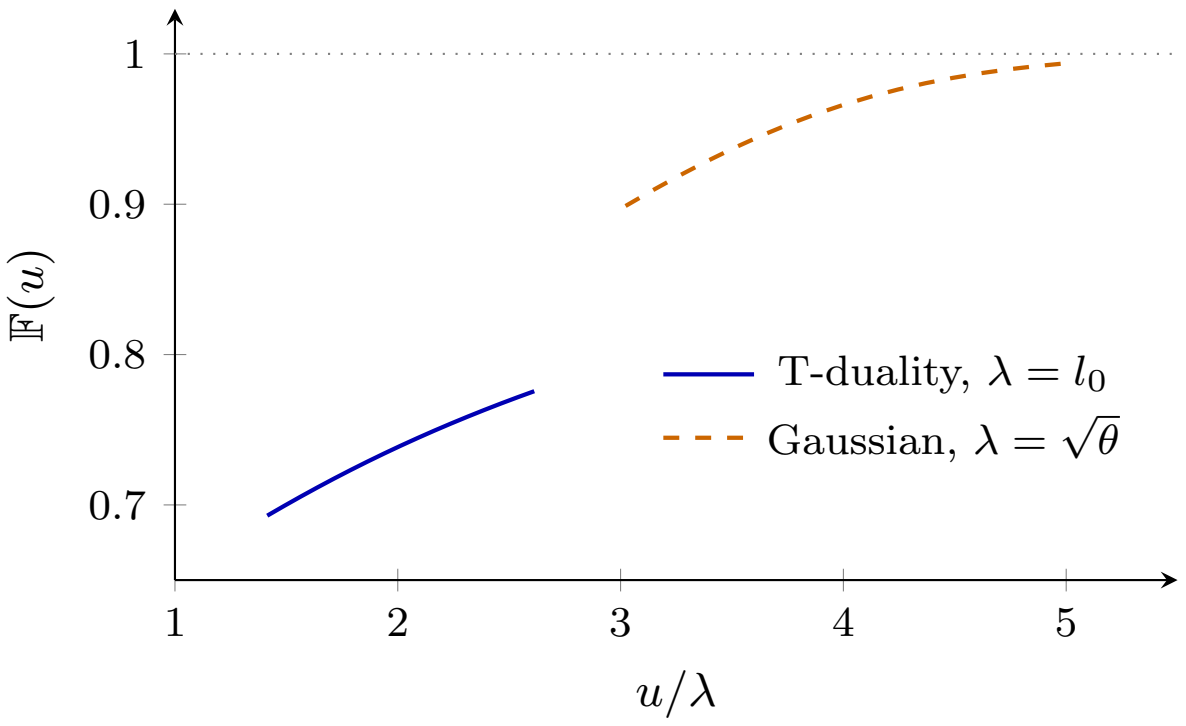
\begin{figure}[t]
\centering
\begin{tikzpicture}
\begin{axis}[width=0.95\columnwidth,height=0.62\columnwidth,
  xmin=1,xmax=5.5,ymin=0.65,ymax=1.03,
  xlabel={$u/\lambda$},ylabel={$\FF(u)$},axis lines=left,
  tick label style={font=\footnotesize},
  legend style={font=\footnotesize,draw=none,fill=none,at={(0.97,0.3)},anchor=east}]
  \addplot[blue!70!black,thick] coordinates {(1.4142,0.69284) (1.4891,0.69925) (1.5640,0.70550) (1.6389,0.71158) (1.7138,0.71749) (1.7887,0.72322) (1.8636,0.72878) (1.9385,0.73417) (2.0134,0.73939) (2.0883,0.74444) (2.1632,0.74934) (2.2381,0.75408) (2.3130,0.75867) (2.3879,0.76312) (2.4628,0.76743) (2.5377,0.77160) (2.6126,0.77563)};
  \addlegendentry{T-duality, $\lambda=l_0$}
  \addplot[orange!80!black,thick,dashed] coordinates {(3.0224,0.89883) (3.1448,0.90932) (3.2672,0.91932) (3.3896,0.92877) (3.5120,0.93761) (3.6343,0.94579) (3.7567,0.95328) (3.8791,0.96008) (4.0015,0.96618) (4.1239,0.97159) (4.2462,0.97635) (4.3686,0.98049) (4.4910,0.98404) (4.6134,0.98707) (4.7357,0.98962) (4.8581,0.99174) (4.9805,0.99348)};
  \addlegendentry{Gaussian, $\lambda=\sqrt\theta$}
  \addplot[gray,dotted,domain=1:5.5]{1};
\end{axis}
\end{tikzpicture}
\caption{The ratio $\FF=\Phth/\Phph$ along the extremal branches of two smeared-source black holes, with $\lambda$ the smearing length of each. Each curve runs from the neutral limit to the point where the bare mass vanishes, and stays below one, as required by Eq.~\eqref{eq:smeared}.}
\label{fig:FFcompare}
\end{figure}

As a second member of the class we consider Gaussian smearing, which arises in black holes inspired by noncommutative geometry~\cite{NicoliniSmailagicSpallucci2006,AnsoldiNicolini2007}. Here $g_M=g_Q=\gamma(\tfrac32,r^2/4\theta)/\Gamma(\tfrac32)$, where $\gamma$ is the lower incomplete gamma function and $\sqrt\theta$ is the smearing length. We construct the charged solution as above, with $M$ the total mass, and find $I_\infty=(2\pi\theta)^{-1/2}$. From the neutral endpoint to the point where the bare mass vanishes, $\FF$ increases toward unity while remaining below it. Figure~\ref{fig:FFcompare} shows that the Gaussian profile produces a smaller mismatch than the more slowly decaying T-duality profile. Both profiles favor opposite charges.

Keeping the RN terms $Q^2/r^2$ and $\varphi=Q/r$ while smearing only the mass gives $\FF=1/h(u)>1$. Smearing only the mass thus opens the like-charge channel, while smearing the charge as well closes it and opens the opposite one. This example retains a central singularity, so there the open channel does bear on cosmic censorship.

We now turn to nonlinear electrodynamics. The regular ABG solution has
\begin{equation}
f=1-\frac{2Mr^2}{(r^2+Q^2)^{3/2}}+\frac{Q^2r^2}{(r^2+Q^2)^2},
\label{eq:ABG}
\end{equation}
and radial electric field
\begin{equation}
 E_r=Qr^4\left[\frac{r^2-5Q^2}{(r^2+Q^2)^4}
 +\frac{15}{2}\frac{M}{(r^2+Q^2)^{7/2}}\right].
\end{equation}
Both terms are total derivatives, and integrating one has $\varphi(u)=\int_u^\infty E_r\,dr$ gives the horizon potential of Miao and Yang
\begin{equation}
\varphi(u)=\frac{Qu^5}{(u^2+Q^2)^3}+\frac{3M}{2Q}\big(1-\sigma^5\big),
\label{eq:phiABG}
\end{equation}
with 
\begin{equation}
\sigma=\frac{u}{\sqrt{u^2+Q^2}}.
\end{equation}
The metric function $f$ is homogeneous of degree zero in $(r,M,Q)$. Euler's identity and $f'(u)=0$ imply $\Phth=M/Q$. For $Q=1$, $y=u^2$ solves $y^3-y^2-3y-2=0$. Substitution of the positive root into Eq.~\eqref{eq:phiABG} gives $\FF_{\rm ABG}$ slightly above unity (Table~\ref{tab:class}).
Homogeneity extends this result to the entire extremal branch and explains the narrow like-charge interval found by Miao and Yang. The ABG matter theory contains parameters tied to the solution, so varying this family need not describe absorption at fixed couplings. Table~\ref{tab:class} summarizes the kinematic comparison.

\begin{table}[t]
\caption{Classification of extremal charged black holes by $\FF=\Phth/\Phph$. The last column gives the sign of the incident charge, relative to that of the hole, for which the first-order window is open. The mass-smeared metric is singular at $r=0$, like RN; the other three are regular.}
\label{tab:class}
\begin{ruledtabular}
\begin{tabular}{lccc}
Model & Scale & $\FF$ & Open window\\
\hline
RN & none & $1$ & marginal\\
Mass smearing & $l_0$ & $1/h(u)>1$ & like\\
ABG & none & $\simeq1.0025$ & like\\
Gaussian & $\sqrt\theta$ & $<1$ & opposite\\
T-duality & $l_0$ & $\F(u)<1$ & opposite
\end{tabular}
\end{ruledtabular}
\end{table}


\section{Schwinger discharge and the Wald window}\label{sec:pair}
For an extremal black hole with $Q>0$, electric pair production can supply a negative charge near the horizon. Two questions then arise. Can the throat produce charged pairs, and can an escaping quantum carry away enough energy to leave the assumed final geometry below extremality? The first question concerns the local field equation. The second involves the conserved energy at infinity.

Let $e>0$ denote the charge of the outgoing particle and $\omega$ its energy in the gauge $\varphi(\infty)=0$. In the absence of other fluxes, the changes in the ADM mass and charge are $(\delta M,\delta Q)=(-\omega,-e)$. The infalling partner has $q=-e$ and $E=-\omega$. Its future-directed crossing requires $\omega<e\Phph$. Meanwhile, the mass deficit relative to the final extremal solution is
\begin{align}
 M_{\rm ext}(Q-e)-(M-\omega)
 &=\omega-e\Phth \notag\\
 &\quad+\tfrac12 e^2 M_{\rm ext}''(Q)+O(e^3).
\end{align}
At first order, emission into the horizon-removal window therefore requires
\begin{equation}
 e\Phth<\omega<e\Phph,\qquad \omega\ge m ,
 \label{eq:pairband}
\end{equation}
where $m$ is the rest mass of the escaping particle. No massive particle can escape in this interval if $e\Phph\le m$. Even when the interval exists, propagation through the exterior potential can suppress the flux.

For T-duality, $\Phth=\F\Phph$ places the lower edge below the upper edge. For ABG, $\FF_{\rm ABG}>1$ reverses their ordering. Thus ABG can admit a local charged-scalar instability for suitable probes, as Chen, Jusufi and Singleton showed, while ordinary discharge leaves the final mass above the extremal curve at this order. The like-charge window of Sec.~\ref{sec:examples} concerns an incoming positive charge, the opposite direction of charge transfer.

To compare this window with the local threshold, we restore $l_0$ and set $\hbar=1$. Let $u$ be the dimensionful extremal radius and $L_2^2=2/f''(u)$ the squared radius of the $\mathrm{AdS}_2$ throat. For the T-duality potential, the electric field at the horizon is
\begin{equation}
 E_H=-\varphi'(u)=\frac{Qu}{(u^2+l_0^2)^{3/2}},
\end{equation}
and
\begin{equation}
\Phph=\frac{u^2+l_0^2}{u}E_H .
\end{equation}
By Eq.~\eqref{eq:width}, the first-order width per unit charge before imposing the escape threshold is $\Delta E_{\rm W}/e=\Phph[1-\F(u/l_0)]$. In general, $\Phph$ samples the entire exterior field, whereas $E_H$ is local.

The local threshold follows from the near-horizon analysis of Chen, Jusufi and Singleton, which we recall. With $\rho=r-u$, the throat is described by $f\simeq\rho^2/L_2^2$ and $\varphi\simeq\Phph-E_H\rho$.
Consider a minimally coupled scalar of charge $e$, mass $m$ and angular momentum $\ell$ with time dependence $e^{-i\omega t}$, and define $\nu=\omega-e\Phph$. Its radial function $R$ obeys
\begin{align}
 \frac{d}{d\rho}\left(\rho^2\frac{dR}{d\rho}\right)
 +\bigg[&\frac{L_2^4(\nu+eE_H\rho)^2}{\rho^2}-m^2L_2^2\notag\\
 &-\frac{\ell(\ell+1)L_2^2}{u^2}\bigg]R=0 .
\end{align}
At large $\rho$ within the throat, $R\sim\rho^{-1/2\pm\beta}$ with
\begin{equation}
 \beta^2=\frac14+m^2L_2^2+\frac{\ell(\ell+1)L_2^2}{u^2}-(eE_HL_2^2)^2 .
\end{equation}
The exponents become complex when $\beta^2<0$, which gives the instability condition
\begin{equation}
 (eE_H L_2^2)^2>
 L_2^2\left[m^2+\frac{\ell(\ell+1)}{u^2}\right]+\frac14 .
 \label{eq:pairBF}
\end{equation}
The last term is the $\mathrm{AdS}_2$ Breitenlohner--Freedman contribution. The frequency enters only through $\nu$ and drops out of $\beta$. The criterion therefore contains no information about the energy measured at infinity, and the escape condition must be imposed separately.

\begin{figure}[t]
\centering
\includegraphics[width=.98\columnwidth]{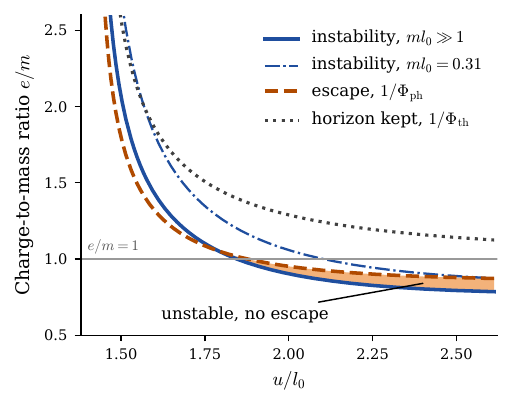}
\caption{Conditions on emitted particles along the physical T-duality branch. Species above the solid (dash-dotted) curve are unstable in the throat for $ml_0\gg1$ ($ml_0=0.31$). Species above the dashed curve can escape, and only those above the dotted curve can do so without removing the horizon. In the shaded region heavy species are unstable but cannot escape.}
\label{fig:escape}
\end{figure}

For a massive $s$ wave at fixed $m$, define $\eta_c$ as the critical value of $e/m$. Equality in Eq.~\eqref{eq:pairBF} gives
\begin{equation}
 \eta_c=\frac{1}{E_H L_2}
 \sqrt{1+\frac{1}{4m^2L_2^2}} .
 \label{eq:etac}
\end{equation}
The outgoing partner must also satisfy $e\Phph>m$, that is, $e/m>1/\Phph$. The two conditions are compared by the ratio
\begin{equation}
 \eta_c\,\Phph=\frac{u^2+l_0^2}{uL_2}\sqrt{1+\frac{1}{4m^2L_2^2}} ,
 \label{eq:ordering}
\end{equation}
in which the electric field cancels. At the neutral endpoint $L_2\to\sqrt3\,l_0$ and the ratio is $\sqrt{3/2}\,\sqrt{1+1/(12m^2l_0^2)}>1$. As the endpoint is approached, the throat instability therefore switches off first, while escape is still allowed. Along the physical branch the ratio decreases. For $ml_0\gg1$ it crosses one at $u\simeq1.79\,l_0$ and reaches $0.900$ at $u_{\rm b}$. Species with $\eta_c<e/m<1/\Phph$ are then unstable in the throat, but their quanta cannot escape (Fig.~\ref{fig:escape}). For $ml_0<0.31$ the ratio exceeds one on the whole physical branch, so every unstable species can also escape. Instability is thus never necessary for the kinematic window to be open, and it is sufficient on the whole branch only for light species. Where the ratio exceeds one, every unstable species can escape, but some species with an open window are stable. Where it is below one, the reverse holds: every species that can escape is unstable, but some unstable species cannot escape. For heavy species, instability is therefore neither necessary nor sufficient over the branch as a whole. The heavy limit also restricts $l_0$. On the physical branch $M\le3.03\,l_0$, so $ml_0\gg1$ is compatible with a test particle, $m\ll M$, only if $l_0\gg\ell_{\rm P}$. For $l_0\sim\ell_{\rm P}$ the extremal holes have Planck-scale masses~\cite{ChenJS}, and the semiclassical description is itself uncertain.

These thresholds can be related to the weak gravity conjecture~\cite{WGC2007}, which in our units requires a species with $e/m\ge1$. The region of instability without escape lies at $e/m<1.053$, and beyond $u\simeq1.88\,l_0$, where $1/\Phph=1$, it lies entirely below $e/m=1$. A species that satisfies the conjecture can therefore be trapped only in the narrow range $1.79<u/l_0<1.88$. Escape, however, does not guarantee that the horizon survives. By Eq.~\eqref{eq:pairband}, a quantum leaves the final mass above the extremal curve only if $\omega<e\Phth$, which requires $e/m>1/\Phth$. On the physical branch $1/\Phth\ge1.12$. For $1/\Phph<e/m<1/\Phth$, every quantum that escapes falls inside the horizon-removal window at first order.

For an elementary charge, $e=\sqrt\alpha\simeq0.0854$ in units of the Planck charge, the decisive quantity is the product $eE_HL_2^2$, which Eq.~\eqref{eq:pairBF} requires to exceed $1/2$ for any mass and any $\ell$. On the physical branch it is largest at $u_{\rm b}$, where
\begin{equation}
 eE_HL_2^2\simeq0.362\,\frac{l_0}{\ell_{\rm P}} ,
 \label{eq:elementary}
\end{equation}
with $\ell_{\rm P}$ the Planck length. For $l_0=\ell_{\rm P}$ an elementary charge therefore never satisfies the instability condition, whatever its mass. The instability requires $l_0\gtrsim1.38\,\ell_{\rm P}$, consistent with the estimate of Chen, Jusufi and Singleton. The energy window itself stays open for light charges, but this mechanism does not populate it.

Near the neutral endpoint the product $(\Delta E_{\rm W}/e)\,\eta_c=[1-\F(u/l_0)]\,\eta_c\Phph$ stays finite and tends to $0.3762$ for $ml_0\gg1$. This is expected, because one factor is proportional to $E_H$ and the other to its inverse.

Whether pairs populate Eq.~\eqref{eq:pairband} depends on the spectrum at infinity. For extremal RN, Lin and Shiu~\cite{LinShiu2025} computed the Schwinger effect in the full geometry and found that it is strongest at the horizon. A similar calculation for the T-duality black hole would have to include transmission through the exterior and the response of the extended source.

\section{Role of backreaction}\label{sec:backreaction}

A second-order treatment along the lines of Sorce and Wald uses the canonical energy of perturbations, which requires the symplectic structure of a covariant action. No complete action of this kind is available for the T-duality geometry, so we can only compare orders in $q$. In RN the extremal window is closed at first order. Hubeny's near-extremal window is of second order, like the self-force, which can therefore close it. For $\FF\neq1$ the window opens at first order. Within the stationary family, a correction quadratic in $q$ can then shrink it but not close it for sufficiently small charges.

A scale for this correction follows from the model itself. The self-energy of a charge smeared over $l_0$ is finite and equals $3\pi q^2/(32\,l_0)$. If this is added to the entry condition, the opposite-charge window survives for
\begin{equation}
 |q|<q_*=\frac{32}{3\pi}\,l_0\,\Phph\,(1-\FF) ,
\label{eq:qstar}
\end{equation}
which gives $q_*/Q\simeq0.56$, $0.40$ and $0.27$ at $u/l_0=1.5$, $2$ and $2.61$. For $l_0=\ell_{\rm P}$ the bound exceeds the elementary charge everywhere on the physical branch except within about $0.002\,l_0$ of the neutral endpoint. The granularity of charge is nevertheless appreciable at this scale. For $1.6\le u/l_0\le2.61$ the hole carries only about $17$ to $38$ elementary charges, so one emission changes $Q$ by $6\%$ to $3\%$, and the second-order term in Eq.~\eqref{eq:secondorder} is $6\%$ to $1\%$ of the first-order width. These fractions scale as $\ell_{\rm P}/l_0$ and grow toward the neutral endpoint, where the test-particle expansion fails.

These estimates do not address the rearrangement of the source, which enters at first order. In units $l_0=1$, the bare mass of the T-duality family shifts by $\delta m_0=E-QI_\infty q$, and the stationary solutions leave the dynamical cost of this change undetermined. A local covariant completion without additional sources would restore $\FF=1$ and close the first-order window. Whether a nonlocal completion would do the same is an open question.

\section{Discussion and conclusions}\label{sec:conclusions}
Within the stationary families studied here, a regular black hole can lose its horizon through the absorption of a charged particle. The sign of the required charge depends on how the source contributes to the mass and electric potential.

The ratio $\FF=\Phth/\Phph$ compares the slope of the extremal mass curve with the potential felt by the particle. When $\FF=1$, the two energy bounds coincide at first order and higher orders determine the outcome. Smearing the bare mass and including the field energy of an extended charge gives $\FF<1$, opening a window for opposite charges. The ABG family gives $\FF>1$ and admits like charges. Regularity alone therefore cannot determine which particles can remove a horizon.

The equality of the two potentials has a simple origin in Einstein gravity coupled solely to nonlinear electrodynamics with fixed couplings. For a static electric solution, Gauss's law gives the displacement $\mathcal{D}=Q/r^2$. Let $\varrho$ be the energy density. Differentiating the exterior field energy with respect to $Q$ at fixed horizon radius and using $4\pi\,\partial\varrho/\partial\mathcal D=E_r$ yields $\Phth=\int_{r_+}^{\infty} E_r\,dr=\varphi(r_+)$. In this description $\partial_M f=-2/r$, which excludes the smeared mass profiles considered here. In the ABG family the couplings themselves depend on the solution parameters.

For the T-duality model, enforcing equality at every horizon would require changing a physical assumption. Keeping the metric would require test charges to couple to $\varphi\F$, which corresponds to a broader charge distribution. Keeping the original potential and mass profile would instead require setting $\F\equiv1$ in Eq.~\eqref{eq:fTD}. The resulting charge term would no longer represent the field energy of the prescribed distribution.

The stationary T-duality example separates horizon loss from singularity formation. The resulting geometry is regular and ultracompact, but the stability of its inner light ring under radial geodesic perturbations does not establish the stability of the object itself.

The decisive dynamical question is how the source responds to absorption. A redistribution of mass or charge can shift the horizon at the same order as the predicted window. For spontaneous discharge, a local throat instability alone cannot determine the escaping flux. A dynamical calculation must track the source response and determine how much energy reaches infinity in the interval~\eqref{eq:pairband}.

\begin{acknowledgments}
Ankit Anand is financially supported by the National Postdoctoral Fellowship (NPDF) of the Anusandhan National Research Foundation (ANRF), India, under Grant No.~PDF/2026/003447, at IIT Bhubaneswar.
\end{acknowledgments}

\bibliographystyle{apsrev4-2}
\bibliography{refs}
\end{document}